\RequirePackage{fix-cm}
\documentclass[preprint,10pt]{elsarticle}
\usepackage[a4paper,textwidth=6.2in,top=26mm,bottom=26mm,headheight=13pt,headsep=13pt]{geometry}
\usepackage{graphicx,placeins,xurl}

\usepackage{amssymb}
\usepackage{bm}
\journal{ }

\begin{document}

\begin{frontmatter}



\title{Spin-vortex-induced loop current qubits in a single bilayer Bi$_2$Sr$_2$CaCu$_2$O$_{8+\delta}$ thin film: Simple realization of multi-qubit operations in three and five nano-island architectures}
 \author[label1]{Yuto Takatsu}
 \author[label2]{Hiroyasu Koizumi}
 
\affiliation[label1]{organization={Graduate School of Pure and Applied Sciences, University of Tsukuba},
  addressline={1-1-1 Tennodai}, 
            city={Tsukuba},
            postcode={305-8577}, 
            state={Ibaraki},
            country={Japan}}
   %       addressline={},
    %       city={},
\affiliation[label2]{organization={Center for Computational Sciences, University of Tsukuba},
   addressline={1-1-1 Tennodai}, 
            city={Tsukuba},
            postcode={305-8577}, 
            state={Ibaraki},
            country={Japan}}

%\author{Hiroyasu Koizumi}

%\affiliation{organization={Center for Computational Sciences, University of Tsukuba},%Department and Organization
 %           addressline={1-1-1 Tennodai}, 
%            city={Tsukuba},
  %          postcode={305-8577}, 
%            state={Ibaraki},
 %           country={Japan}}

\begin{abstract}
We theoretically explore the qubit use of “spin-vortex-induced loop currents (SVILCs)” predicted to exist in a single bilayer  Bi$_2$Sr$_2$CaCu$_2$O$_{8+\delta}$ (Bi-
2212) thin film in a cuprate superconductivity theory. We consider architectures with three and five nano-islands;
each island contains four SVILCs that provide a single qubit (or qudit), and nearby islands are connected by quantum
dots that provide coupling between the states in the connected islands to perform multi-qubit (or multi-qudit) gates.
 We choose two SVILC current patterns as qubit states in each island in this work; and consider 8 energy levels in  three nano-island, and 32 energy levels in five 
 nano-island architectures. 
We demonstrate that 
Landau-Zener type transitions between them are possible by external current feeding,
and show that the CCNOT gate (Toffoli gate) and the CCCCNOT gate
can be realized with a single Landau-Zener transition in the three nano-island and five nano-island architectures, respectively.
This suggests the present architecture achieves complicated multi-qubit gates (involving the T gate) in a relatively simple manner compared to other realizations of qubits.
\end{abstract}



%\begin{keyword}



%\end{keyword}

\end{frontmatter}


\section{Introduction}
We consider cuprate superconductors with high transition temperatures as candidate hosts for qubits. 
For that purpose, a bilayer Bi$_2$Sr$_2$CaCu$_2$O$_{8+\delta}$ (Bi-2212) thin film will be ideal since high quality thin films with superconducting transition temperature above liquid nitrogen temperature are obtainable \cite{WANG201213,Jiang:2014aa,Jindal:2017aa,adfm.201807379,SHEN202135067,nwac089,KEPPERT2023157822}.

Note that no widely accepted mechanism of the high transition temperature cuprate superconductivity exists at present. However, it is widely-accepted that the elucidation
of it requires a marked departure from the standard theory based on the BCS one.
It is also noteworthy that experimentally obtained London moment mass (the free electron mass $m_e$) disagrees with the BCS prediction mass (the effective mass $m^\ast$ of the normal state) indicates that a fundamental revision for
supercurrent flow explanation may be need in the standard theory \cite{Hirsch2013b, koizumi2021}.

One of the present authors has put forward a new theory of superconductivity
that encompasses the BCS one and may elucidate the cuprate superconductivity \cite{koizumi2022,koizumi2022b,koizumi2023}. 
It preserves major experimental results explained by the BCS theory, and also resolves
the London moment mass discrepancy problem in the standard theory \cite{koizumi2021}. The supercurrent generation is
explained as a consequence of an emergent $U(1)$ gauge field which arises from the
singularities of the many-body wave function; this gauge field gives rise to a Berry connection that is added to the electromagnetic vector potential. The supercurrent is generated by this connection, and the mass appears in the current is the same as the one
that appears in the coupling of electrons to the electromagnetic vector potential.

Note that the gauge invariance problem remained in the original derivation of the Meissner effect in the BCS theory \cite{BCS1957}.
To restore the gauge invariance, the mode arising from the fluctuation of the number of electron-pairs was required \cite{Anderson1958a,Anderson1958b,Nambu1960}.
Actually, Anderson and Weinberg \cite{Anderson66,Weinberg} stressed that `fluctuation of the number of the supercurrent carriers
and the appearance of its conjugate phase variable' 
is the most important characteristics of superconducting states. 
The emergent gauge field considered in the present work provides the required mode, $\chi$ mode, that takes into account the fluctuation of the number of 
electrons participate in the supercurrent.

The new theory predicts the presence of coherence-length-sized spin-vortices and accompanying loop currents (we call them {\em spin-vortex-induced loop currents} or {\em SVILCs})
in the bulk of cuprate superconductors \cite{Taya:2025aa}.
The presence of coherence-length-sized spin-vortices and accompanying loop currents ({\em spin-vortex-induced loop currents} or {\em SVILCs}) are highly plausible from the following facts 
%\cite{Koizumi2011,koizumi1,koizumi2,koizumi3,koizumi4,KoizumiDrude}
: 1) the superconducting transition temperature for the optimally doped cuprates corresponds to the stabilization temperature of the coherence-length-sized loop currents \cite{Kivelson95}, and the experiment using Bi$_2$Sr$_2$CaCu$_2$O$_{8+\delta}$ (Bi-2212) thin films has confirmed that the superconducting transition is the BKT type \cite{D3RA02701E}; 2) theoretical calculations based on the stabilization of the SVILCs yield reasonable superconducting transition temperatures \cite{HKoizumi2015B,Koizumi2017}; 3)
the magnetic excitation spectra observed  may be taken as the evidence for the existence of nano-sized spin-vortices \cite{Neutron,Hidekata2011}; 4) the presence of SVILCs explains the polar Kerr effect measurement \cite{Kerr1}, enhanced Nernst effect measurement \cite{Nernst}, and the neutron scattering measurement \cite{neutron2015}.

Recently, spin-vortices have been observed in the cupare superconductors \cite{Wang:2023aa};
although the observed spin-textures are different from the predicted spin-vortices, experiments with improved spatial resolution and sensitivity may detect the predicted nano-sized spin-vortices.

This paper concerns the use of these predicted SVILCs as qubits.
Several strong points are expected in the SVILC qubit for achieving the next step of the quantum computer development, namely, {\em the construction of a fully fault-tolerant quantum computer with over 100 logical qubits}.
They are

\begin{enumerate}

\item Each SVILC qubit is characterized by non-zero integral topological quantum number (or winding number); thus, it is resilient against small perturbations. We may say that SVILC qubits are topologically protected.

\item The size of SVILC is in the order of  10 nm including the coupler between qubits; thus, many qubits can be assembled in a small space.

\item The operation temperature may be elevated to the liquid nitrogen temperature since the cuprate becomes superconducting at the liquid nitrogen temperature in the ambient pressure. 

\item Qubit controls can be achieved by the Landau-Zener transitions using external currents as adiabatic parameters. This allows to 
use architectures similar to those used in classical computers based on semiconductor electronic circuits.

\end{enumerate}

We have already reported some model calculations that show the usability of the SVILCs as qubits; they are manipulated by the Landau-Zener transition \cite{Nori2010} using external currents as controlling parameters \cite{Taya:2025aa,Koizumi:2022aa}.
In the present work, we extend it and examine the realization of the CCNOT and CCCCNOT gates with the central island electronic state of
three and five nano-island architecures, respectively, as the target qubit. 
The present work indicates the architecture considered enable complicated multi-qubit gates 
involving the T gates \cite{science.aee7961} in simpler manners.
This will be an important advantage of the qubit proposed in this work.

The organization of the present work is as follows: In Section~\ref{subss:result:qubit_state}, we explain qubit states in a single bilayer nano-island model. This nano-island is the building block of the architectures we will examine in the present work.
Then, we consider a three nano-island architecture in Section~\ref{subss:3Nano-Islands}. We use different current states from the ones used for our previous work \cite{Taya:2025aa} since they are more convenient to realize multi-qubit operations. We show that the CCNOT gate is achieved with a single Landau-Zener transition. 
In Section~\ref{subss:5Nano-Islands}, a five nano-island architecture is considered, showing that the CCCCNOT gate can be achieved with a single Landau-Zener transition. Lastly, we conclude the present work in Section~\ref{sec6}.

\section{Single-island model and choice of qubit states}
  \label{subss:result:qubit_state}

\begin{figure}[htbp]
\centering
\includegraphics[width=.54\linewidth]{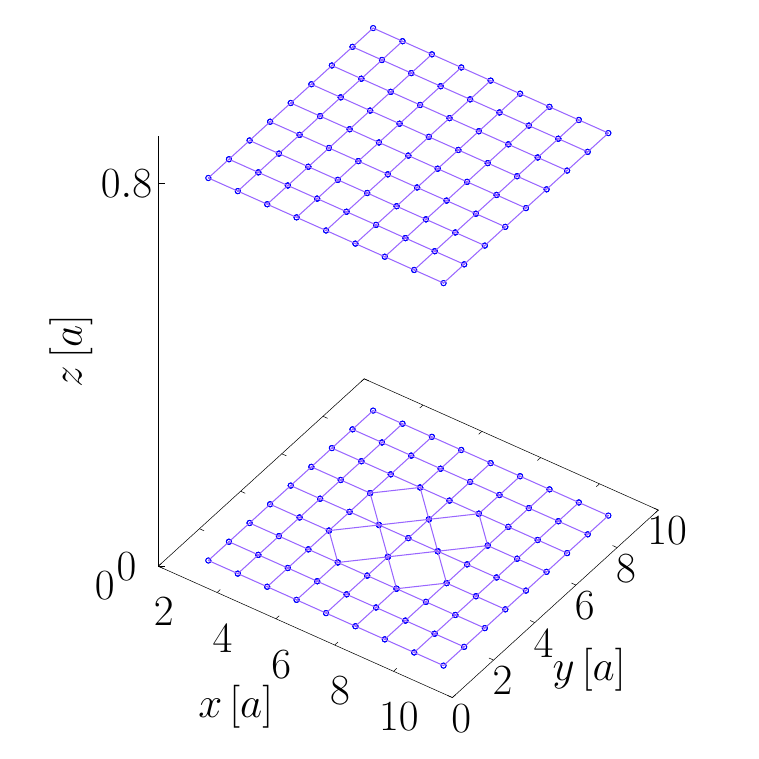}
\caption{Single bilayer nano-island. Open blue circles mark accessible Cu sites in the bulk (lower) and surface (upper) layers. The four omitted bulk sites host small polarons. Purple lines mark hopping paths. Lengths are in units of the in-plane nearest-neighbour Cu spacing $a$.}\label{fig:unit}
\end{figure}

Each nano-island consists of two CuO$_2$ planes, one surface layer and one bulk layer (Fig.~\ref{fig:unit}). We retain only the Cu sites and represent each plane by a $9\times9$ lattice. In the bulk layer, we assume that strong hole--lattice coupling localises four holes as small polarons due to
the stabilization supplied by the adjacent charge-reservoir-layers. In the surface layer, on the other hand, the absence of the empty-space-side charge-reservoir-layer is assumed to suppress small-polaron formation. 
%We use the same nominal hole density in both layers. 
The model Hamiltonian, parameter values, and self-consistent calculation method are described in Supplementary Material.

\begin{figure}[htbp]
\centering
\ifdefined\pdfinclusioncopyfonts\pdfinclusioncopyfonts=1\relax\fi\includegraphics[width=\linewidth]{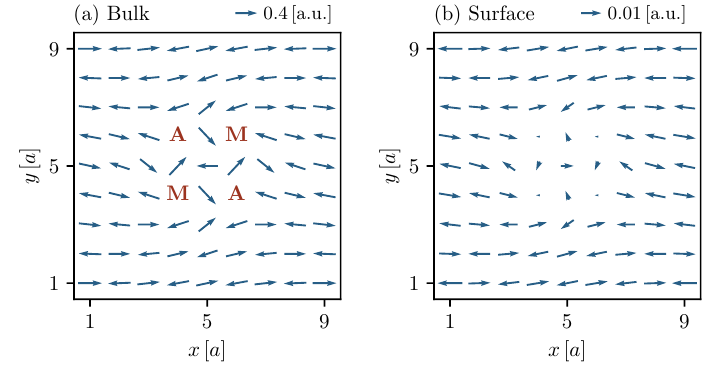}
\caption{In-plane spin moments in a single nano-island. The arrows show the expectation values of the in-plane spin components in atomic units a.u.
(a): Bulk layer. The reference arrow represents a spin moment of 0.4~a.u. `M' and `A' denote spin winding numbers of $+1$ and $-1$, respectively, after removal of the antiferromagnetic background.
(b): Surface layer. The reference arrow represents a spin moment of 0.01~a.u.
In both panels the arrows include the alternating antiferromagnetic component. The coordinates are in units of the nearest-neighbour Cu spacing $a$.}\label{fig:spin}
\end{figure}

The four bulk-layer polarons in Fig.~\ref{fig:unit} occupy sites $(4,4)$, $(4,6)$, $(6,4)$ and $(6,6)$.
Figure~\ref{fig:spin} shows the mean-field spin distribution used for the current maps. The median magnitude of the in-plane spin moments in the bulk layer is approximately 40 times that in the surface layer. Four spin vortices also emerge in the surface layer through the self-consistent calculation, although no spin winding numbers are specified for this layer.

In Fig.~\ref{fig:spin}, in-plane spin moments in a single nano-island are depicted.
Labels `M' and `A' indicate winding numbers of spin-vortices.
The spin winding number around a single vortex is
\begin{eqnarray}
 w_C[\xi]={ 1 \over {2 \pi}} \oint_C \nabla \xi \cdot d{\bf r},
 \label{VwindingN}
\end{eqnarray}
where $C$ encircles the vortex core and $\xi$ is the in-plane spin angle. After removing the antiferromagnetic background, we label vortices with winding numbers $+1$ and $-1$ by `M' and `A', respectively.

We also use the winding number of the current phase around an oriented loop $C$; it is defined as
\begin{eqnarray}
 w_C[\chi]={ 1 \over {2 \pi}} \oint_C \nabla \chi \cdot d{\bf r},
 \label{eq:phase-winding}
\end{eqnarray}
where $\chi$ is the angular variable associated with the Berry phase \cite{Taya:2025aa}. Single-valuedness of the electronic wave function around $C$ requires
\begin{eqnarray}
 w_C[\chi]+ w_C[\xi]=\mbox{even number}.
 \label{wcomb-eq}
\end{eqnarray} 
Consult Refs.~\cite{Taya:2025aa,Koizumi2022aa} for the detailed reason for the above requirement.
Since $w_C[\xi]=\pm1$ around each hole in the bulk layer, Eq.~(\ref{wcomb-eq}) requires $w_C[\chi]$ to be odd. In the present study, we restrict the initial winding numbers of $\chi$ to $+1$ and $-1$, giving sixteen combinations for the four holes.

We calculate the current on each bond by differentiating the total energy with respect to the phase difference of $\chi$ across that bond (see Eq.~(S13) in the Supplementary Material). 
To obtain a stationary current distribution, we solve a system of equations composed of the current conservation at all sites minus one and the winding number constraints of all loops. The minus one here arises from the fact that the calculation is performed under the conservation of the total charge.

% applying one-tenth of the calculated phase-difference correction at each iteration. 
%Each update preserves the sum of the bond phase differences around each hole. We reconstruct the site phases directly from the converged bond phase differences.

\begin{figure}[htbp]
\centering
\ifdefined\pdfinclusioncopyfonts\pdfinclusioncopyfonts=1\relax\fi\includegraphics[width=\linewidth]{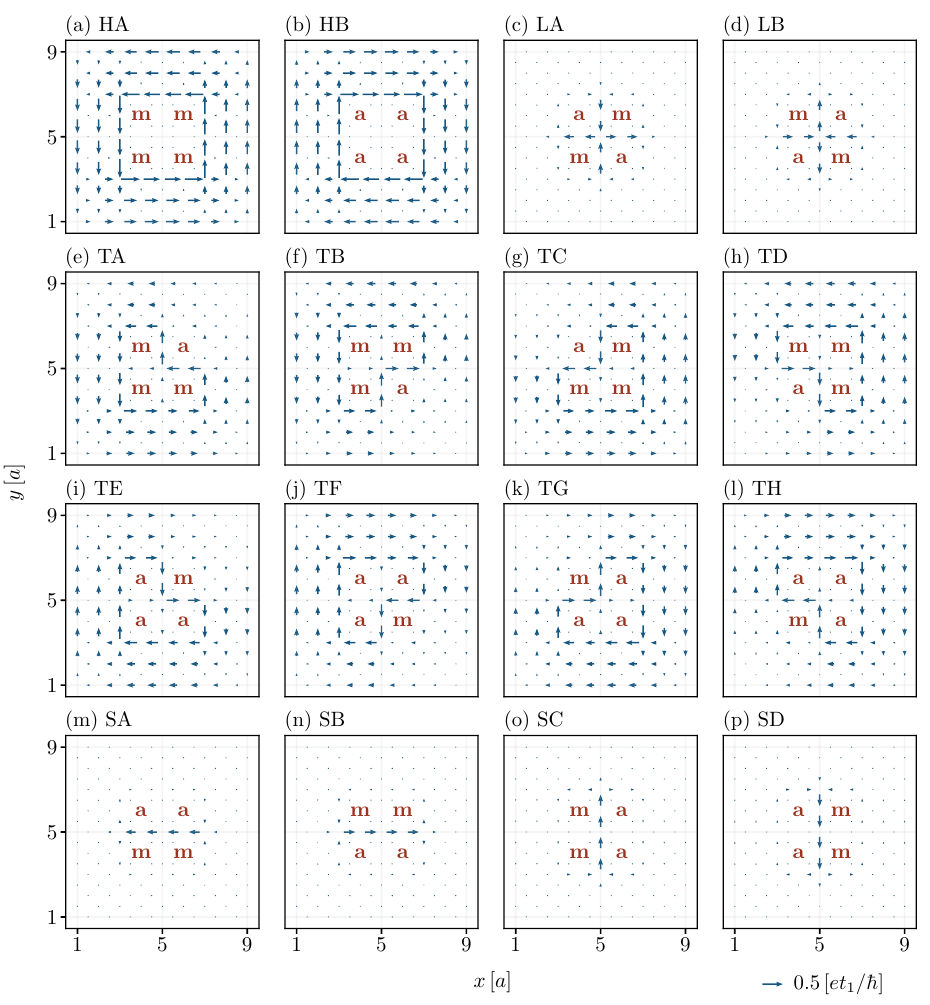}
\caption{Bulk bond currents in the sixteen states of a single nano-island at zero external current, calculated using the spin distribution in Fig.~\ref{fig:spin}.
(a): HA. (b): HB. (c): LA. (d): LB.
(e): TA. (f): TB. (g): TC. (h): TD.
(i): TE. (j): TF. (k): TG. (l): TH.
(m): SA. (n): SB. (o): SC. (p): SD.
In each panel, lower-case m and a denote the winding numbers $+1$ and $-1$, respectively, initially assigned to the current phase $\chi$ around each hole. The coordinates are in units of the nearest-neighbour Cu spacing $a$. The reference arrow represents $0.5\,et_1/\hbar$ in all panels. Figure~\ref{fig:oneenergy} shows how the total energy of each of these sixteen states varies with the external current.}\label{fig:unitcurrent}
\end{figure}

We use the hopping integral between nearest-neighbour Cu sites in a CuO$_2$ plane, $t_1=0.2\,\mathrm{eV}$, as the unit of energy. The corresponding unit of current is $et_1/\hbar=48.7\,\mu\mathrm{A}$. Figure~\ref{fig:unitcurrent} shows the bulk currents at zero external current for all sixteen combinations. In each case, the maximum site-current residual is below $10^{-6}\,et_1/\hbar$.

\begin{figure}[htbp]
\centering
\includegraphics[width=\linewidth]{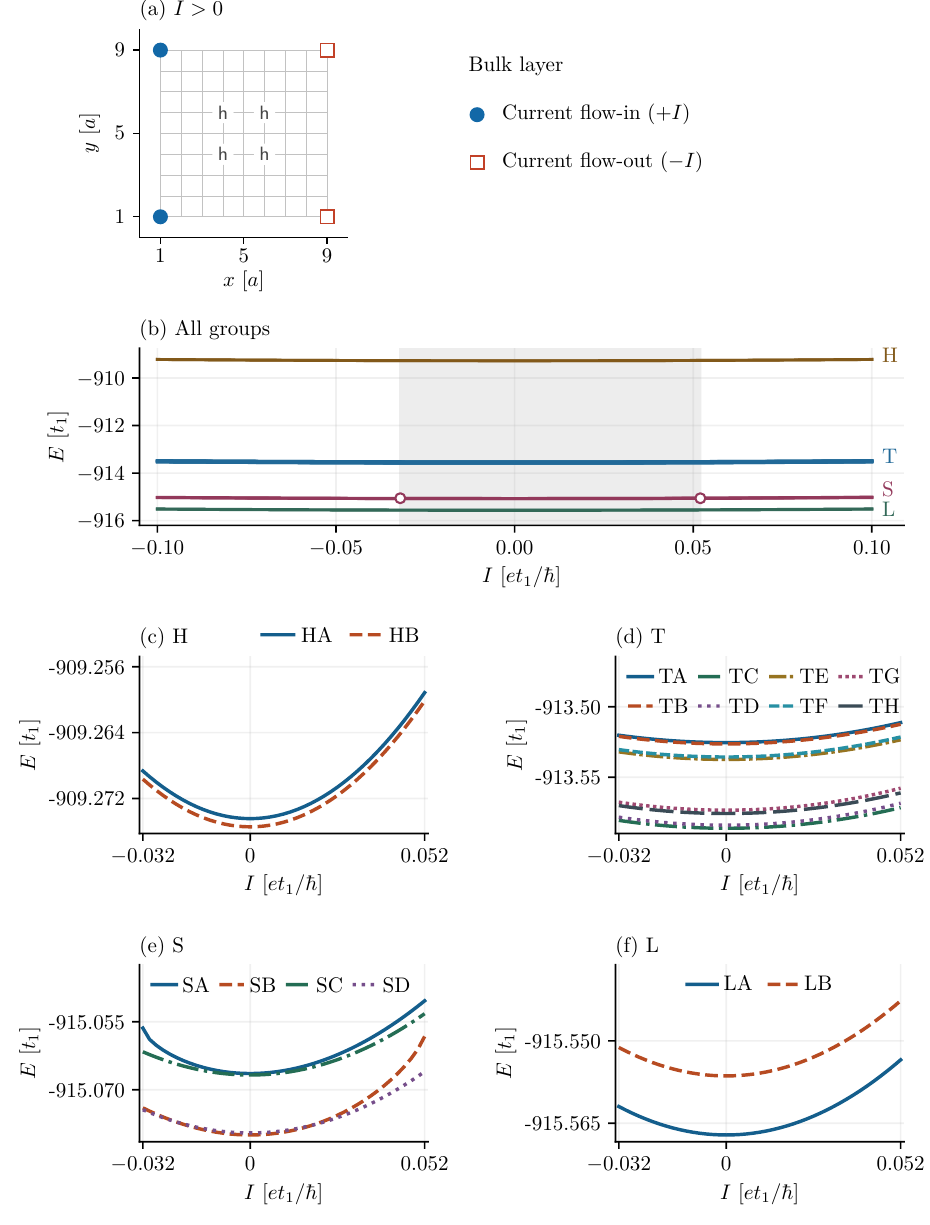}
\caption{Total energies corresponding to the sixteen current patterns in Fig.~\ref{fig:unitcurrent} as a function of the external current $I$ at zero magnetic field.
(a): For $I>0$, the current enters the bulk layer at the two left corners and leaves at the two right corners, with $I$ per contact. The total incoming current is $2I$. The directions reverse for $I<0$. The four sites marked \textsf{h} host the localised holes (Fig.~\ref{fig:unit}).
(b): All four groups. The open circles mark the last sampled points before the solutions for SA and SB reach their respective turning points. The shaded interval spans the currents for which all sixteen states were tracked.
(c)--(f): Energy levels in the H, T, S and L groups, respectively, within this interval on separate energy scales.}\label{fig:oneenergy}
\end{figure}

We vary the external current $I$ shown in Fig.~\ref{fig:oneenergy}(a) from $-0.1\,et_1/\hbar$ to $+0.1\,et_1/\hbar$ in steps of $0.002\,et_1/\hbar$. 
%We use a fixed reference electronic state for the energy sweep and a separately converged mean field for the current maps in Fig.~\ref{fig:unitcurrent}.
Figure~\ref{fig:oneenergy}(b) shows the total energy of each of the sixteen states as a function of the external current.
% at zero magnetic field. 
We tracked fourteen of the sixteen states over the full current range. The shaded interval, $-0.032\,et_1/\hbar\le I\le 0.052\,et_1/\hbar$, covers the sampled currents for which we could track all sixteen states. At each of these currents, the levels fall into four groups. Figures~\ref{fig:oneenergy}(c)--(f) show the H, T, S and L energy level groups, respectively, in descending order of energy. HA lies above HB throughout this interval (Fig.~\ref{fig:oneenergy}(c)).

Our previous study \cite{Taya:2025aa} focused on the four current patterns in the S group in Fig.~\ref{fig:oneenergy}(e). In the present study, we use TB and TC in Figs.~\ref{fig:unitcurrent}(f) and (g), respectively, as the two states of a qubit. TC is always the lowest level in the T group. TA and TB are the two highest levels in the interval shown in Fig.~\ref{fig:oneenergy}(d). At zero external current the TB--TC energy difference is about $0.060\,t_1$ ($12\,\mathrm{meV}$). The initial winding-number assignments for TB and TC differ only by interchanging the values at $(6,4)$ and $(4,6)$.

\section{Crossings of central-flip pairs in the three-island system}
\label{subss:3Nano-Islands}
\begin{figure}[htbp]
\centering
\includegraphics[width=.78\linewidth]{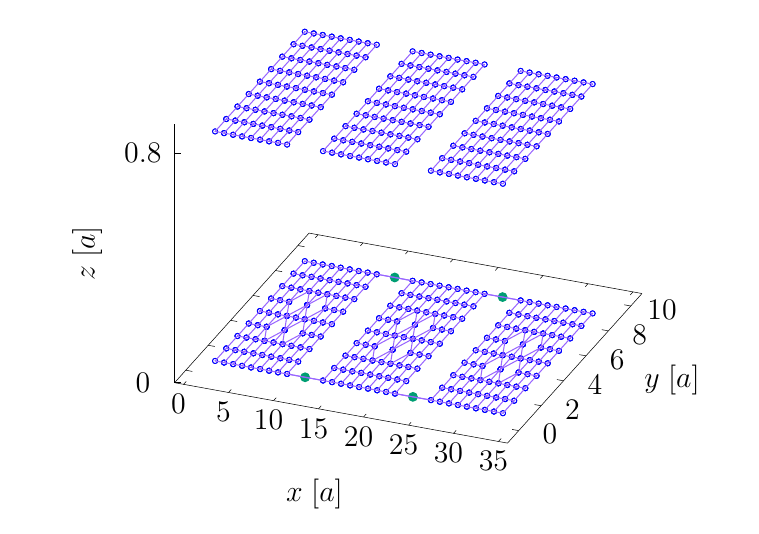}
\caption{Three bilayer nano-islands coupled by four atomic-sized quantum dots. Open blue circles mark Cu lattice sites in the bulk and surface layers. Filled green circles mark quantum dots in the bulk layer. Lines show the hopping paths.}\label{fig:threegeom}
\end{figure}

Two outer-nano-islands couple to a centre-nano-island through quantum dots in the bulk layer (Fig.~\ref{fig:threegeom}). We take electronic states in the centre-nano-island as the target qubit and those in the left and right outer-nano-islands as control qubits. The electronic states in each nano-island are either of the two loop-current states TB and TC introduced in the previous section. The three nano-islands therefore have eight electronic states, totally.

We call the combination of loop-current states on the outer-nano-islands the \emph{outer-island configuration}. Two configurations that differ only in the state of the centre-nano-island form a \emph{central-flip pair}.

Let $N$ denote the total number of nano-islands. For each central-flip pair, we keep the outer-nano-island states fixed and subtract the total energy with the 
centre-nano-island in TC from that with the centre-nano-island in TB, before magnetic mixing.

\begin{figure}[!htbp]
\centering\includegraphics[width=\linewidth]{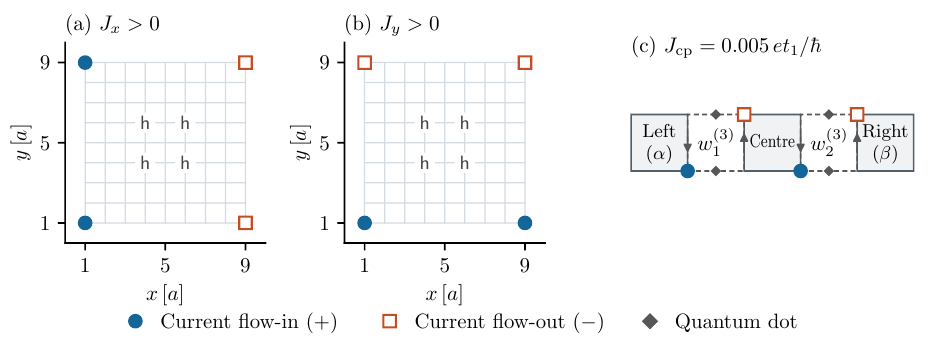}
\caption{External and coupling currents in the three nano-island system.
(a): For $J_x>0$, current enters at the two left corners of the centre-nano-island and leaves at the two right corners.
(b): For $J_y>0$, current enters at the two bottom corners and leaves at the two top corners.
(c): Steady coupling currents between neighbouring nano-islands. The coupling current per contact is $J_{\rm cp}=0.005\,et_1/\hbar$. The left and right 
outer-nano-island states are $\alpha$ and $\beta$, respectively. Grey diamonds mark quantum dots. The arrows indicate the counterclockwise orientation of the dashed loops used to define $w_1^{(3)}$ and $w_2^{(3)}$.
In (a) and (b), the four sites marked \textsf{h} host the localised holes in the bulk layer of the centre-nano-island. In all panels, blue circles mark sites where current enters and open red squares mark sites where it leaves.}\label{fig:inputs}
\end{figure}

For $N=3$, $\alpha$ and $\beta$ denote the left and right outer-nano-island states, respectively (Fig.~\ref{fig:inputs}(c)). Each of the four choices of $(\alpha,\beta)$ defines a central-flip pair with energy difference\[
 \Delta E_{\alpha\beta}^{(3)}=E_{\alpha\beta\,\mathrm{TB}}^{(3)}-E_{\alpha\beta\,\mathrm{TC}}^{(3)}.
\]
The last entry in each energy subscript specifies the state of the centre-nano-island (TB or TC). If $\Delta E_{\alpha\beta}^{(3)}>0$, the configuration with TC at the centre has the lower total energy. Other levels can also cross, but only these pairs correspond to a target qubit flip that preserves both control qubits.

\FloatBarrier
We vary the two components $J_x$ and $J_y$ of the external current applied to the centre-nano-island as shown in Figs.~\ref{fig:inputs}(a) and (b). Each configuration defines an energy surface over this current plane. The intersection of the two surfaces of a central-flip pair is a seam, along which $\Delta E_{\alpha\beta}^{(3)}=0$. A sweep at fixed $J_y$ can cross a projected seam more than once. Each intersection is a \emph{crossing point}. Its $J_x$ coordinate is the \emph{crossing current}.

In addition to the external currents $J_x$ and $J_y$, we consider two sets of parameters: the coupling currents between neighbouring nano-islands via quantum dots and the winding numbers of the inter-island loops as seen in Fig.~\ref{fig:inputs}(c). We fix the directions of the coupling currents and vary their common magnitude $J_{\rm cp}$.

We denote the winding number of the current phase around inter-island loop $C_i$ by $w_i^{(N)}=w_{C_i}[\chi]$ (see Eq.~(\ref{eq:phase-winding})). The loop index runs over $i=1,2$ for $N=3$ and $i=1,\ldots,4$ for $N=5$. Each loop follows the facing bulk-layer edges of two neighbouring islands and passes through the two quantum dots that connect them. We orient these loops counterclockwise as viewed from above the $xy$ plane. The two winding numbers $w_1^{(3)}$ and $w_2^{(3)}$ in Fig.~\ref{fig:inputs}(c) correspond to the left--centre and centre--right loops, respectively, and are specified separately from the winding numbers of $\chi$ around the holes within each nano-island and from the spin winding numbers.
\setlength{\intextsep}{5pt}\enlargethispage{\baselineskip}

\setlength{\intextsep}{20pt plus 2pt minus 2pt}

\begin{figure}[htbp]
\centering
\includegraphics[width=\linewidth]{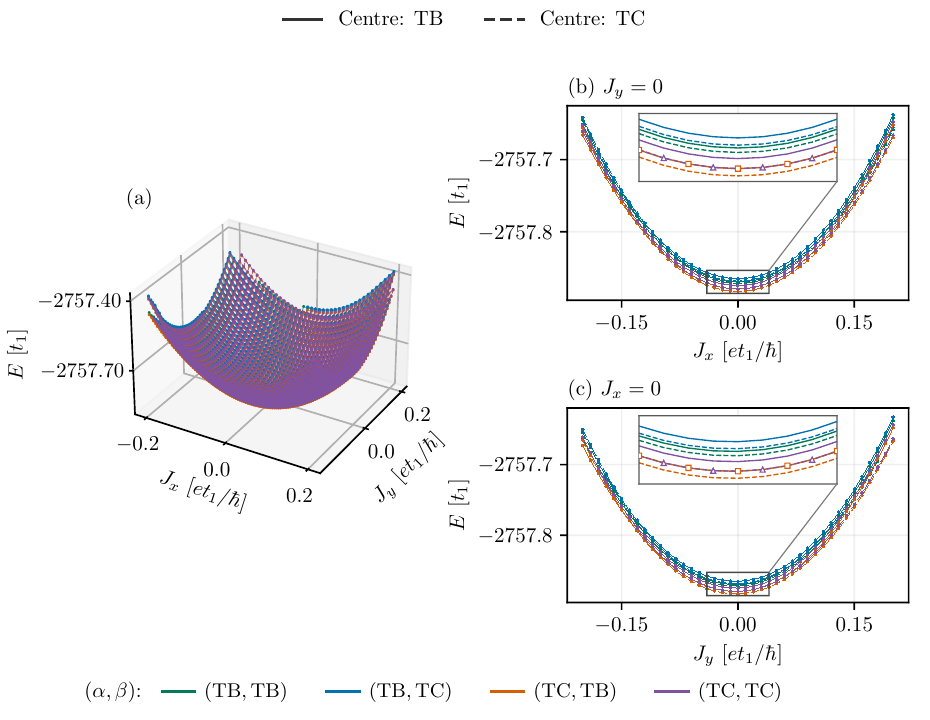}
\caption{Total energies of the eight states of the three nano-island system. Both inter-island loops have $w_i^{(3)}=-2$, and $J_{\rm cp}=0.005\,et_1/\hbar$.
(a): The eight energy surfaces on a $41\times41$ grid with $|J_x|,|J_y|\leq0.20\,et_1/\hbar$.
(b): Energy levels as a function of $J_x$ at $J_y=0$.
(c): Energy levels as a function of $J_y$ at $J_x=0$.
Colours identify $(\alpha,\beta)$, the states of the left and right outer-nano-islands, respectively. Solid and dashed lines indicate TB and TC on the 
centre-nano-island, respectively.
The insets show all eight levels for $|J_x|\leq0.04\,et_1/\hbar$ in (b) and $|J_y|\leq0.04\,et_1/\hbar$ in (c). 
%Lines join adjacent validated samples.
 Squares on the solid $(\mathrm{TC,TB})$ curve and triangles on the dashed $(\mathrm{TC,TC})$ curve distinguish two nearly degenerate levels at the origin.}\label{fig:threeenergy}
\end{figure}

\clearpage
We set $w_i^{(3)}=-2$ for $i=1,2$ and impose a steady coupling current $J_{\rm cp}=0.005\,et_1/\hbar$. Each current is specified per contact. We obtain individual bond currents by solving for the phase that satisfies current conservation. Figure~\ref{fig:threeenergy}(a) shows the eight energy surfaces as functions of $J_x$ and $J_y$. The cuts at $J_y=0$ and $J_x=0$ 
plotted in Figs.~\ref{fig:threeenergy}(b) and (c), respectively, show the level ordering near the origin. At the origin, $(\alpha,\beta)=(\mathrm{TB},\mathrm{TC})$ gives the two highest levels and $(\mathrm{TC},\mathrm{TB})$ the two lowest. The four levels with equal left and right outer-nano-island states lie between them.

\begin{figure}[!htbp]
\centering
\includegraphics[width=\linewidth,trim=0bp 12bp 0bp 10bp,clip]{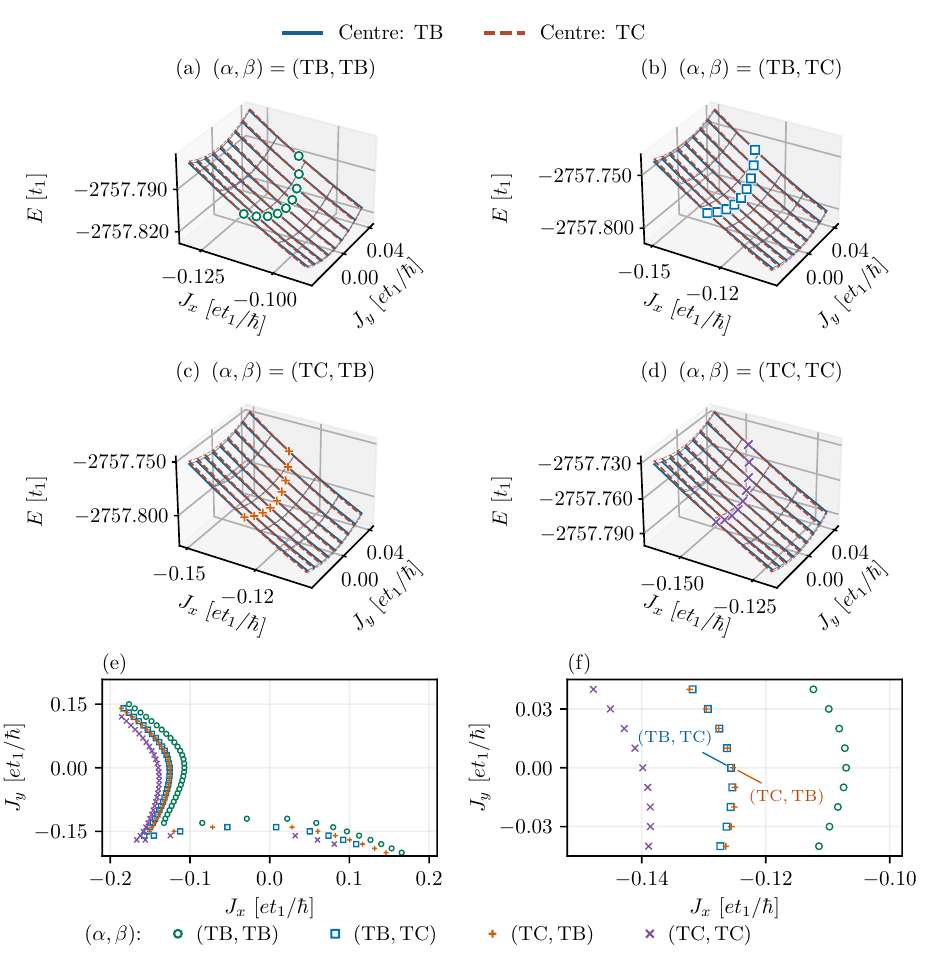}
\caption{Energy surface crossings of the energy surfaces in Fig.~\ref{fig:threeenergy}. For each of the four central-flip pairs in the three nano-island system, the two corresponding energy surfaces in Fig.~\ref{fig:threeenergy}(a) intersect along a seam. Both inter-island loops have $w_i^{(3)}=-2$, and $J_{\rm cp}=0.005\,et_1/\hbar$. The panel labels and markers identify $(\alpha,\beta)$ (left, right).
(a): $(\mathrm{TB,TB})$ (green circles). (b): $(\mathrm{TB,TC})$ (blue squares). (c): $(\mathrm{TC,TB})$ (orange plus signs). (d): $(\mathrm{TC,TC})$ (purple crosses).
Solid blue and dashed red lines show the energies for TB and TC on the centre-nano-island, respectively, at nine fixed $J_y$ values with $|J_y|\leq0.04\,et_1/\hbar$. Markers indicate crossings.
(e): The four seams projected onto the $(J_x,J_y)$ plane.
(f): Enlargement near $J_y=0$, where the $(\mathrm{TB,TC})$ and $(\mathrm{TC,TB})$ markers nearly coincide.
At fixed $J_y$, we locate each zero by linear interpolation over a $J_x$ interval no wider than $6\times10^{-5}\,et_1/\hbar$ in which the energy difference changes sign. We interpolate the crossing energy from the mean of the two energies at each endpoint.}\label{fig:threeseams}
\end{figure}

\clearpage
Figures~\ref{fig:threeseams}(a)--(d) show where the two total-energy surfaces of each central-flip pair intersect. Figure~\ref{fig:threeseams}(e) shows the projections of the four seams onto the $(J_x,J_y)$ plane, one seam per central-flip pair. Each projected seam intersects the line $J_y=0$ once as seen in Fig.~\ref{fig:threeseams}(f). As $J_x$ decreases from zero along this line, the sweep passes through the four crossing points in the order $(\mathrm{TB,TB})$, $(\mathrm{TC,TB})$, $(\mathrm{TB,TC})$ and $(\mathrm{TC,TC})$. 
%Supplementary Table~S1 lists the four crossing currents. 
With TB and TC assigned to logical 0 and 1, respectively, the $(\mathrm{TC,TC})$ crossing point is a candidate for implementing CCNOT.

\enlargethispage{\baselineskip}
At each crossing point, we call the central-flip pair under consideration the \emph{target pair}. At each of the four crossing currents on the $J_y=0$ cut, we compared all 28 pairs of levels before magnetic mixing. Only the target pair was degenerate within numerical accuracy. %(Supplementary Table~S1).
For each of the other three central-flip pairs, we calculated the absolute energy difference between its two levels. The smallest of these differences was about $256\,\mu\mathrm{eV}$ at the $(\mathrm{TB,TB})$ and $(\mathrm{TC,TC})$ crossings and about $4.4\,\mu\mathrm{eV}$ at the $(\mathrm{TB,TC})$ and $(\mathrm{TC,TB})$ crossings.

\FloatBarrier
At $J_y=0$, the $(\mathrm{TB,TC})$ and $(\mathrm{TC,TB})$ crossing currents differ by only $2.7\times10^{-4}\,et_1/\hbar$ as seen in Fig.~\ref{fig:threeseams}(f). This proximity may make it difficult to address either crossing separately. A single sweep can, however, pass through both crossing points while avoiding those for $(\mathrm{TB,TB})$ and $(\mathrm{TC,TC})$. If the sweep preserves the two control bits $c_l$ and $c_r$ and flips the target bit $t$ exactly when they differ, the resulting operation~is~\mbox{$t\rightarrow t\oplus c_l\oplus c_r$}, where $\oplus$ denotes addition modulo 2.

\begin{figure}[!htbp]
\centering
\includegraphics[width=\linewidth]{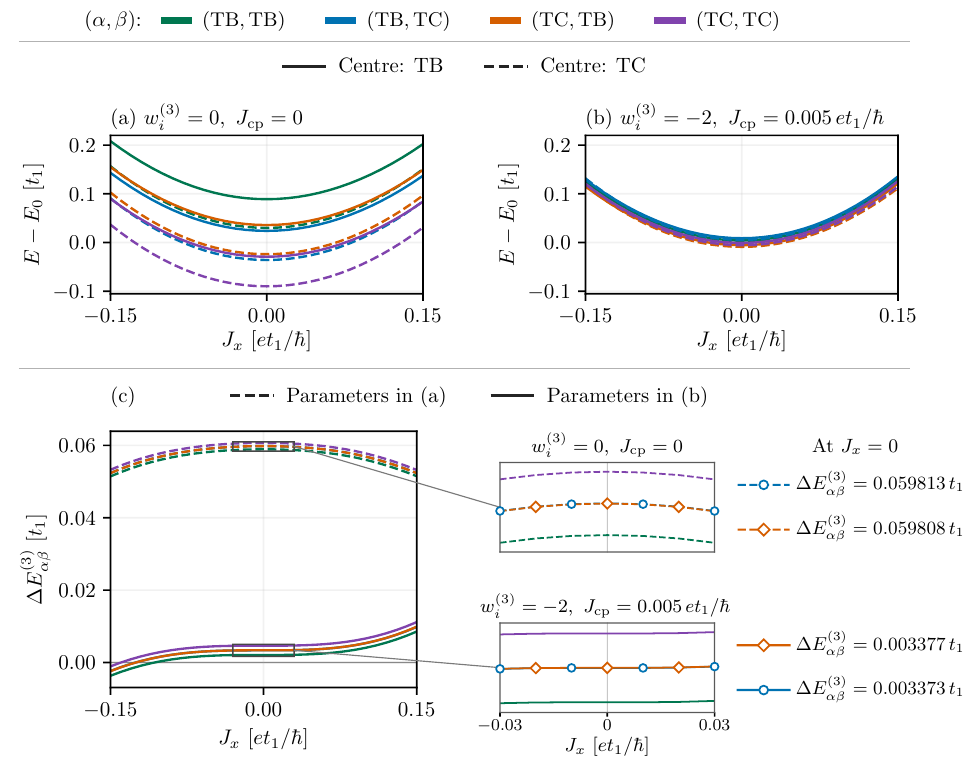}
\caption{Energy levels and energy differences in the three nano-island system at $J_y=0$. In all panels, colours identify $(\alpha,\beta)$ (left, right), as in Fig.~\ref{fig:threeenergy}.
(a): Energy levels for $w_i^{(3)}=0$ and $J_{\rm cp}=0$.
(b): Energy levels for $w_i^{(3)}=-2$ and $J_{\rm cp}=0.005\,et_1/\hbar$, from Fig.~\ref{fig:threeenergy}(b) for $|J_x|\leq0.15\,et_1/\hbar$.
In (a) and (b), both inter-island loops have the indicated winding number. Solid and dashed lines denote TB and TC on the centre-nano-island, respectively. For each parameter set, $E_0$ is the mean of the eight energies at $J_x=J_y=0$.
(c): Energy difference $\Delta E_{\alpha\beta}^{(3)}$ for each outer-nano-island configuration. The dashed and solid curves correspond to the parameter sets used in (a) and (b), respectively. The two boxed regions are enlarged on the right for $|J_x|\leq0.03\,et_1/\hbar$. Alternating circles for $(\mathrm{TB},\mathrm{TC})$ and diamonds for $(\mathrm{TC},\mathrm{TB})$ distinguish the two nearly coincident curves. The numbers give the corresponding energy differences at $J_x=0$ in units of $t_1$.}\label{fig:controlthree}
\end{figure}

\FloatBarrier
With both inter-island winding numbers and both coupling currents set to zero, quantum-dot hopping is still present and the levels at the origin group by the number of nano-islands in TB (Fig.~\ref{fig:controlthree}(a)). Figure~\ref{fig:controlthree}(b) shows the same current range for $w_i^{(3)}=-2$ and $J_{\rm cp}=0.005\,et_1/\hbar$ as seen in  Fig.~\ref{fig:threeenergy}(b). As shown in Fig.~\ref{fig:controlthree}(c), at $J_x=J_y=0$, all four central-flip pairs have smaller energy differences under the conditions of Fig.~\ref{fig:controlthree}(b) than under those of Fig.~\ref{fig:controlthree}(a).

For the conditions in Fig.~\ref{fig:controlthree}(a), $\Delta E_{\alpha\beta}^{(3)}$ remains positive for all four outer-nano-island configurations throughout the sampled $31\times31$ grid with $|J_x|,|J_y|\leq0.15\,et_1/\hbar$. To isolate the effect of the winding numbers, we keep $J_{\rm cp}=0$ and change both $w_i^{(3)}$ from $0$ to $-2$. Each central-flip pair now crosses on the $J_y=0$ cut.

With both winding numbers fixed at $-2$ and $J_y=0$, the crossing current for $(\mathrm{TB,TC})$ is closest to that for $(\mathrm{TC,TC})$. Increasing $J_{\rm cp}$ from $0$ to $0.005\,et_1/\hbar$ increases the separation between these two crossing currents by about $7\%$.

\FloatBarrier
\section{Crossings of central-flip pairs in the five-island system}
\label{subss:5Nano-Islands}
\begin{figure}[htbp]
\centering
\begin{minipage}[c]{.59\linewidth}
\centering\makebox[\linewidth][l]{\hspace*{0.145\linewidth}\vphantom{(a)}\raisebox{-21bp}[0pt][0pt]{(a)}}\par\smallskip
\includegraphics[width=\linewidth]{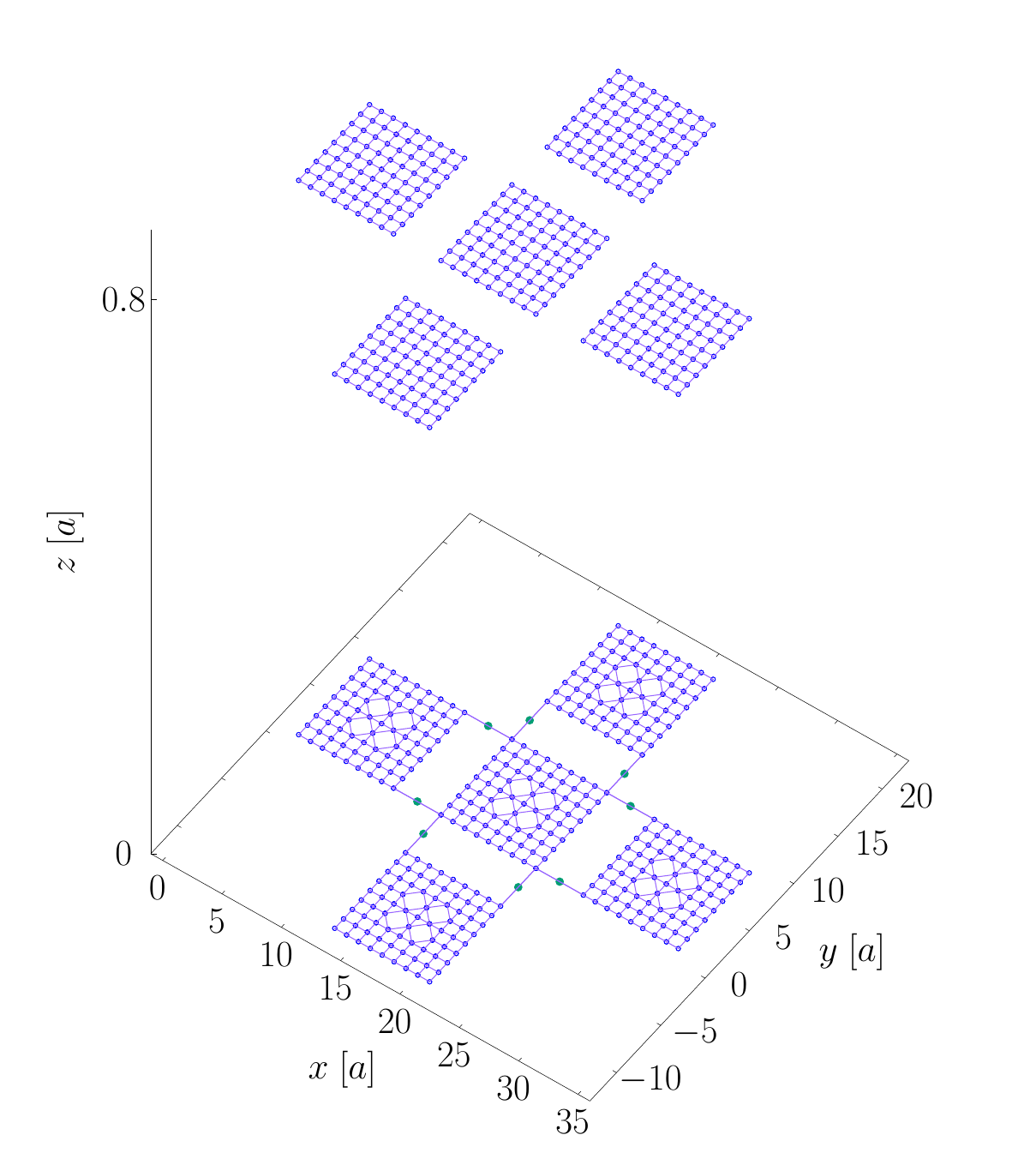}
\end{minipage}\hfill
\begin{minipage}[c]{.37\linewidth}
\centering\makebox[\linewidth][l]{(b) $J_{\rm cp}=0.005\,et_1/\hbar$}\par\smallskip
\includegraphics[width=\linewidth]{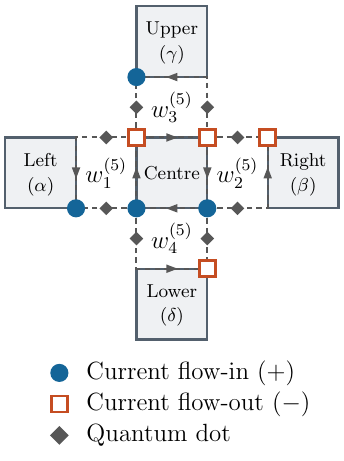}
\end{minipage}
\caption{Five-island geometry and steady coupling currents. (a): The four outer-nano-islands couple to the centre-nano-island through quantum dots in the bulk layer. Open blue circles denote Cu sites and filled green circles denote quantum dots.
(b): Steady coupling currents between the centre-nano-island and the four outer-nano-islands. The coupling current per contact is $J_{\rm cp}=0.005\,et_1/\hbar$. The labels $(\alpha,\beta,\gamma,\delta)$ give the left, right, upper and lower outer-nano-island states, respectively. Blue circles mark sites where current enters and open red squares mark sites where it leaves. Grey diamonds denote quantum dots. The arrows indicate the counterclockwise orientation of the dashed loops used to define $w_i^{(5)}$ for $i=1,\ldots,4$.}\label{fig:fivegeom}
\end{figure}

We add two more nano-islands in the same plane to the three nano-island system, one above and one below the centre-nano-island, to form the cross shape as
shown in Fig.~\ref{fig:fivegeom}(a). As in the three nano-island system, we apply external currents to the centre-nano-island and coupling currents between the centre-nano-island and each of the four outer-nano-islands as seen in Fig.~\ref{fig:fivegeom}(b). The contact sites and directions for $J_x$ and $J_y$ remain unchanged as seen in Figs.~\ref{fig:inputs}(a) and (b). The loops in Fig.~\ref{fig:fivegeom}(b) keep indices $1,2$ for the left and right junctions and add indices $3,4$ for the upper and lower junctions, respectively. The four winding numbers are specified individually. Here we choose $w_i^{(5)}=-2$ for $i=1,\ldots,4$ in the counterclockwise orientation shown, and set $J_{\rm cp}=0.005\,et_1/\hbar$ at each coupling contact.

For $N=5$, we add $\gamma$ and $\delta$ for the upper and lower outer-nano-island states as seen in Fig.~\ref{fig:fivegeom}(b). The 32 configurations form sixteen central-flip pairs, one per $(\alpha,\beta,\gamma,\delta)$, with energy difference\[
 \Delta E_{\alpha\beta\gamma\delta}^{(5)}=E_{\alpha\beta\gamma\delta\,\mathrm{TB}}^{(5)}-E_{\alpha\beta\gamma\delta\,\mathrm{TC}}^{(5)}.
\]

\begin{figure}[htbp]
\centering
\includegraphics[width=\linewidth]{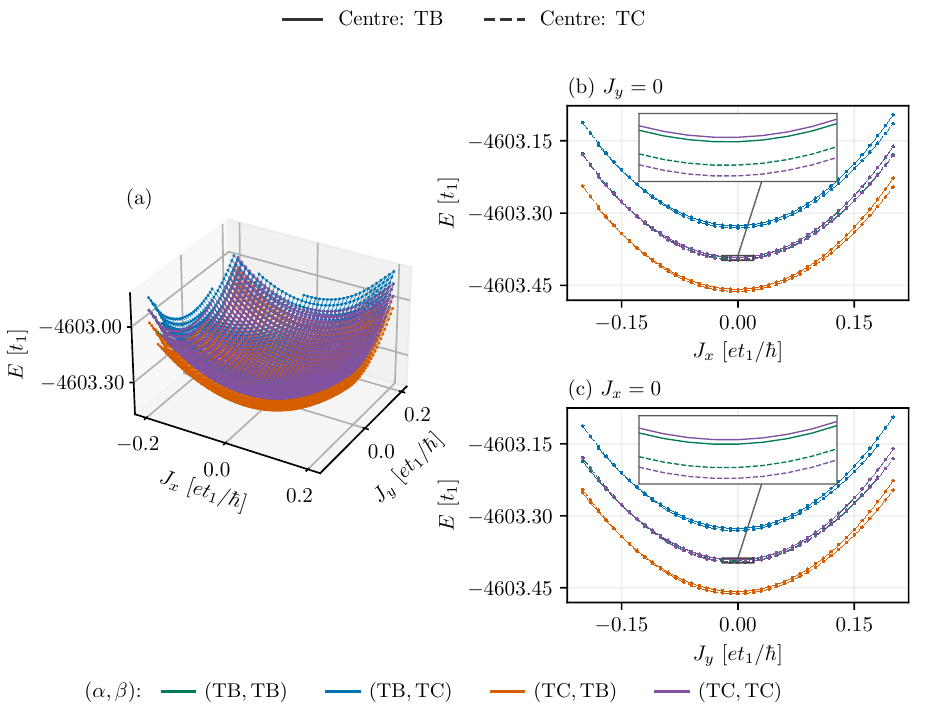}
\caption{Total energies of the five-island system with both the upper and lower outer-nano-islands in TC ($\gamma=\delta=\mathrm{TC}$). The eight states correspond one-to-one to those of the three nano-island system in Fig.~\ref{fig:threeenergy}. All four inter-island loops have $w_i^{(5)}=-2$, and $J_{\rm cp}=0.005\,et_1/\hbar$.
(a): The eight energy surfaces on a $41\times41$ grid with $|J_x|,|J_y|\leq0.20\,et_1/\hbar$.
(b): Energy levels as a function of $J_x$ at $J_y=0$.
(c): Energy levels as a function of $J_y$ at $J_x=0$.
Colours identify $(\alpha,\beta)$, the states of the left and right islands, respectively. Solid and dashed lines indicate TB and TC on the centre island, respectively.
The insets show the four middle levels for $(\mathrm{TB,TB})$ and $(\mathrm{TC,TC})$, for $|J_x|,|J_y|\leq0.02\,et_1/\hbar$ along the respective cuts. Lines join adjacent validated samples.}\label{fig:fiveenergy}
\end{figure}

Fixing $\gamma=\delta=\mathrm{TC}$ leaves eight states corresponding one-to-one to those of the three nano-island system. Figure~\ref{fig:fiveenergy}(a) shows their energy surfaces. The insets in the cuts at $J_y=0$ and $J_x=0$ (Figs.~\ref{fig:fiveenergy}(b) and (c), respectively) resolve the four middle levels near the origin. These correspond to $(\mathrm{TB,TB})$ and $(\mathrm{TC,TC})$ on the left and right, with either TB or TC at the centre.

\begin{figure}[htbp]
\centering
\includegraphics[width=\linewidth,trim=0bp 12bp 0bp 10bp,clip]{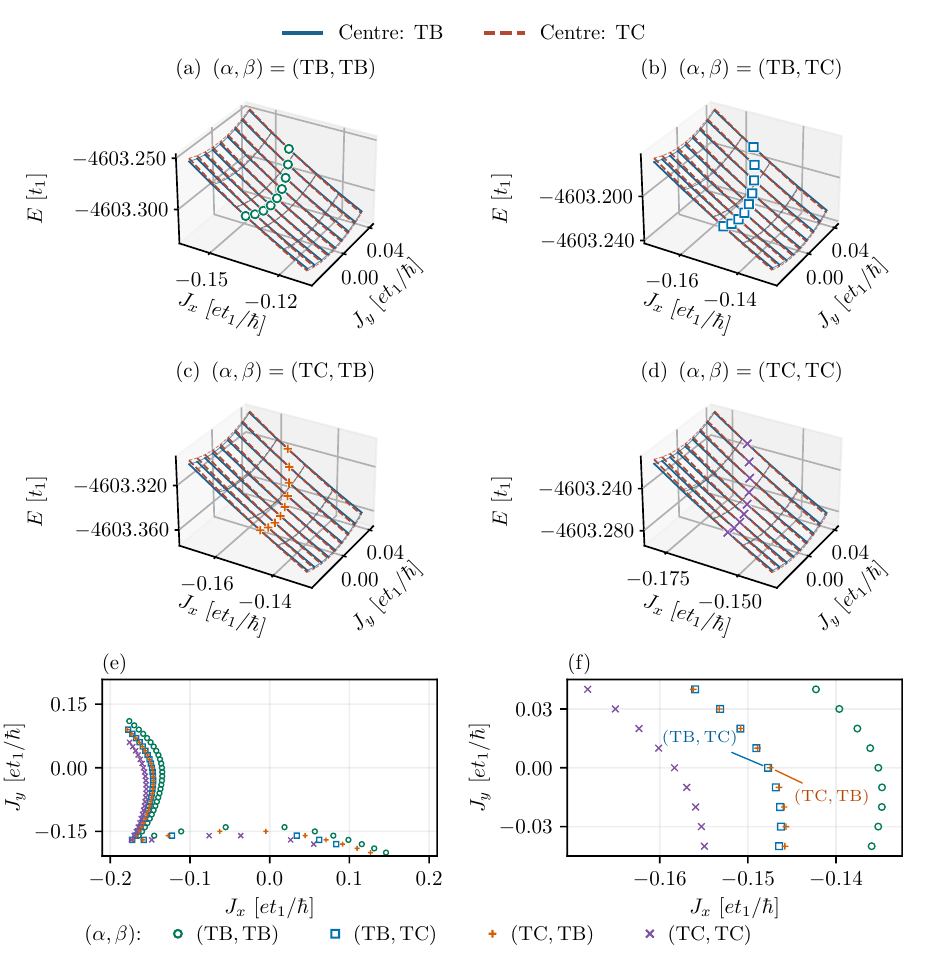}
\caption{Energy surface crossings of the energy surfaces in Fig.~\ref{fig:fiveenergy}. With the upper and lower outer-nano-islands fixed in TC ($\gamma=\delta=\mathrm{TC}$), the eight states in Fig.~\ref{fig:fiveenergy}(a) form four central-flip pairs. The two energy surfaces of each pair intersect along a seam. All four inter-island loops have $w_i^{(5)}=-2$, and $J_{\rm cp}=0.005\,et_1/\hbar$. The panel labels and markers identify $(\alpha,\beta)$ (left, right).
(a): $(\mathrm{TB,TB})$ (green circles). (b): $(\mathrm{TB,TC})$ (blue squares). (c): $(\mathrm{TC,TB})$ (orange plus signs). (d): $(\mathrm{TC,TC})$ (purple crosses).
Solid blue and dashed red lines show the energies for TB and TC on the centre island, respectively, at nine fixed $J_y$ values with $|J_y|\leq0.04\,et_1/\hbar$. Markers indicate crossings.
(e): The four seams projected onto the $(J_x,J_y)$ plane.
(f): Enlargement near $J_y=0$, where the $(\mathrm{TB,TC})$ and $(\mathrm{TC,TB})$ markers nearly coincide.
At fixed $J_y$, we locate each zero by linear interpolation over a $J_x$ interval no wider than $6\times10^{-5}\,et_1/\hbar$ in which the energy difference changes sign. We interpolate the crossing energy from the mean of the two energies at each endpoint.}\label{fig:fiveseams}
\end{figure}

\begin{figure}[!htbp]
\centering
\includegraphics[width=\linewidth]{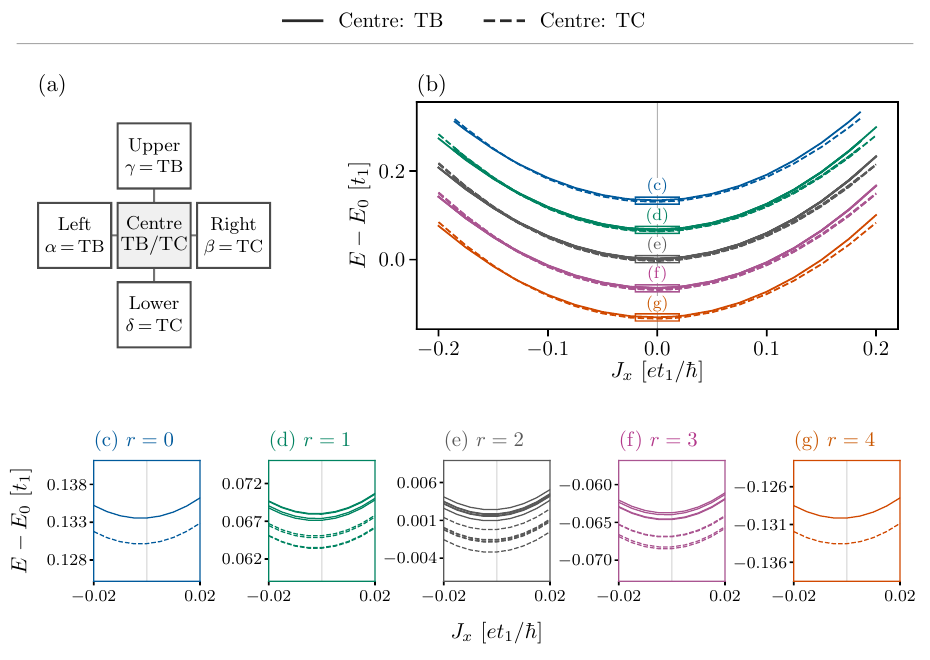}
\caption{Energy groups of the five-island system for $w_i^{(5)}=-2$ on all four loops and $J_{\rm cp}=0.005\,et_1/\hbar$.
The two states in each central-flip pair differ only in the state of the centre island, TB (solid line) or TC (dashed line).
(a): Reference configuration of the outer-nano-islands, $(\alpha,\beta,\gamma,\delta)=(\mathrm{TB},\mathrm{TC},\mathrm{TB},\mathrm{TC})$ (left, right, upper, lower), which gives the two highest levels at $J_x=J_y=0$.
(b): All 32 levels at $J_y=0$, relative to their mean $E_0$ at $J_x=J_y=0$.
Panels (c)--(g) enlarge the boxed regions in (b). Here $r$ is the number of outer-nano-islands whose states differ from those in (a).
(c): $r=0$ (one pair). (d): $r=1$ (four pairs). (e): $r=2$ (six pairs). (f): $r=3$ (four pairs). (g): $r=4$ (one pair).
Each enlargement covers $|J_x|\leq0.02\,et_1/\hbar$ and an energy range of $0.016\,t_1$. 
%Supplementary Fig.~S3(a)--(c) compares the three coupling conditions.
}\label{fig:allaxial}
\end{figure}

With the upper and lower outer-nano-islands fixed in TC, Figs.~\ref{fig:fiveseams}(a)--(d) show where the two total-energy surfaces of each of the four central-flip pairs intersect. Figure~\ref{fig:fiveseams}(e) shows the projections of the four seams onto the $(J_x,J_y)$ plane. As $J_x$ decreases from zero along $J_y=0$, the sweep passes through the four crossing points (Fig.~\ref{fig:fiveseams}(f)) in the order $(\mathrm{TB,TB})$, $(\mathrm{TC,TB})$, $(\mathrm{TB,TC})$ and $(\mathrm{TC,TC})$, as in the three-island system (Fig.~\ref{fig:threeseams}(f)). The proximity of the two inner crossing points may make it difficult to address them individually. We then allow the upper and lower outer-nano-islands to occupy either TB or TC and compare the crossing currents of all sixteen central-flip pairs.
\newpage
\enlargethispage{\baselineskip}
Allowing the upper and lower outer-nano-islands to occupy TB or TC gives 32 five nano-island states. Figure~\ref{fig:allaxial}(b) shows all 32 energies on one cut. At $J_x=J_y=0$, the highest pair has outer-island configuration $(\mathrm{TB,TC,TB,TC})$ in the order left, right, upper, lower. Let $r$ denote the number of 
outer-nano-islands whose states differ from this reference configuration (Fig.~\ref{fig:allaxial}(a)). Each unit increase in $r$ lowers the pair by one energy group. The groups with $r=0,1,2,3,4$ contain $1,4,6,4,1$ central-flip pairs, respectively (Figs.~\ref{fig:allaxial}(c)--(g)). Each pair contributes two levels. Fixing the upper and lower outer-nano-islands in TC selects the eight states shown in Fig.~\ref{fig:fiveenergy}. At the origin, the relative energies for the four choices of $(\alpha,\beta)$ follow the same pattern as in the three nano-island system (Fig.~\ref{fig:threeenergy}). In this five nano-island subset, the eight levels form three clearly separated groups.

On the $J_y=0$ cut, each of the sixteen outer-nano-island configurations gives a distinct crossing point for its central-flip pair. For each fixed $(\gamma,\delta)$, the four crossings corresponding to the four combinations of $(\alpha,\beta)$ occur in the same order as in the three nano-island system. 
%Supplementary Fig.~S1 shows the projected seams for all sixteen pairs. Supplementary Table~S1 lists the crossing currents for both systems and the minimum absolute energy differences for the other pairs at each current.

The crossing currents and the energies at the origin follow different grouping rules. In both systems the crossing currents group by the number of 
outer-nano-islands in TC (see Supplementary Fig.~S2(a,b)). Each additional TC shifts the group towards more negative $J_x$. In the five nano-island system the configurations with all outer islands in TB or all in TC lie at opposite ends of the crossing sequence. Both belong to the $r=2$ energy group (Fig.~\ref{fig:allaxial}(e)) because each differs from the reference configuration on two nano-islands.

We compared all 496 pairs of levels at each of the sixteen crossing currents. In both systems, the absolute energy difference within the target pair was below $6\times10^{-5}\,\mu\mathrm{eV}$ at every crossing. In the five nano-island system, the smallest absolute energy difference among the other pairs was $0.0183\,\mu\mathrm{eV}$, between two levels outside the target pair.

At the two crossings for which the four outer-nano-islands were all in TB or all in TC, the minimum absolute energy difference among the other fifteen central-flip pairs was about $220\,\mu\mathrm{eV}$. At each of the other fourteen crossings, it was below $49\,\mu\mathrm{eV}$.

At the candidate CCCCNOT crossing with all outer-nano-islands in TC, the smallest absolute energy difference between levels with different outer-nano-island configurations was about $12\,\mu\mathrm{eV}$. Both levels lay below the target pair. The nearest other level was about $113\,\mu\mathrm{eV}$ from the target pair.

%The three coupling conditions in Supplementary Fig.~S3(a)--(c) show how the five energy groups form. 

With $w_i^{(5)}=0$ on all four loops and $J_{\rm cp}=0$, the energy differences for the sixteen central-flip pairs at the origin are all close to the isolated 
nano-island value of about $0.060\,t_1$. With the other islands fixed, the left outer-, upper outer- and centre-nano-islands favour TC, whereas the right and lower outer-nano-islands favour TB.

We fit the 32 energies at the origin by least squares using a common offset and one TB--TC energy difference per~island. The largest absolute residual is below $10^{-3}\,t_1$. Counting changes from the lowest-energy five-island configuration orders the states into six groups of $1,5,10,10,5,1$ levels.

To isolate the effect of the winding numbers, we keep $J_x=J_y=J_{\rm cp}=0$ and change all four $w_i^{(5)}$ from $0$ to $-2$. For each outer-nano-island, the mean absolute TB--TC energy difference increases from about $0.053\,t_1$ to $0.066\,t_1$, averaged over the sixteen configurations of the other nano-islands. On each outer-nano-island the contribution of quantum-dot hopping to the TB--TC energy difference changes sign and increases the absolute energy difference. The interlayer hopping contribution changes little. Most of the quantum-dot hopping contribution comes from the junction of the nano-island being flipped. For the 
centre-nano-island, the mean absolute energy difference falls to about one eighteenth of its original value. The change in the interlayer hopping contribution accounts for about 99\% of this reduction. With $w_i^{(5)}=-2$ on all four loops the interlayer bonds in the upper-left and lower-right parts of the centre island favour opposite centre-nano-island states, and their contributions largely cancel. 
%Supplementary Figs.~S4 and~S5 give the bond map and the outer-junction contributions, respectively.

At $J_x=J_y=0$, the 32 energy levels thus form five well-separated groups according to $r$. For each fixed configuration of the outer-nano-islands, the two levels corresponding to TB and TC on the centre-nano-island lie close together within the same group. Subtracting the two energies removes the offset common to a pair. For example, with $w_i^{(5)}=-2$ on all four loops and $J_{\rm cp}=0$ (see the two bands highlighted in the inset of Supplementary Fig.~S3(e); it contains two 
central-flip pairs with $r=1$ and two with $r=3$). The energy group alone therefore does not determine the energy difference within a central-flip pair.

Along $J_y=0$, all sixteen energy differences $\Delta E_{\alpha\beta\gamma\delta}^{(5)}$ remain positive at the sampled currents for $w_i^{(5)}=0$ on all four loops and $J_{\rm cp}=0$ over the range $|J_x|\leq0.20\,et_1/\hbar$. With $w_i^{(5)}=-2$ on all four loops and $J_{\rm cp}=0$, a negative $J_x$ brings each pair to a crossing. Applying the coupling current shifts these crossing currents by configuration-dependent amounts (see Supplementary Fig.~S3(g)).

To examine the effect of the external current, we now hold the winding numbers and coupling currents fixed. We define the bond-current response as the change in current on a given bond relative to its value at $J_x=J_y=0$ for the same island configuration.

\begin{figure}[!htbp]
\centering\ifdefined\pdfinclusioncopyfonts\pdfinclusioncopyfonts=1\relax\fi\includegraphics[width=\linewidth]{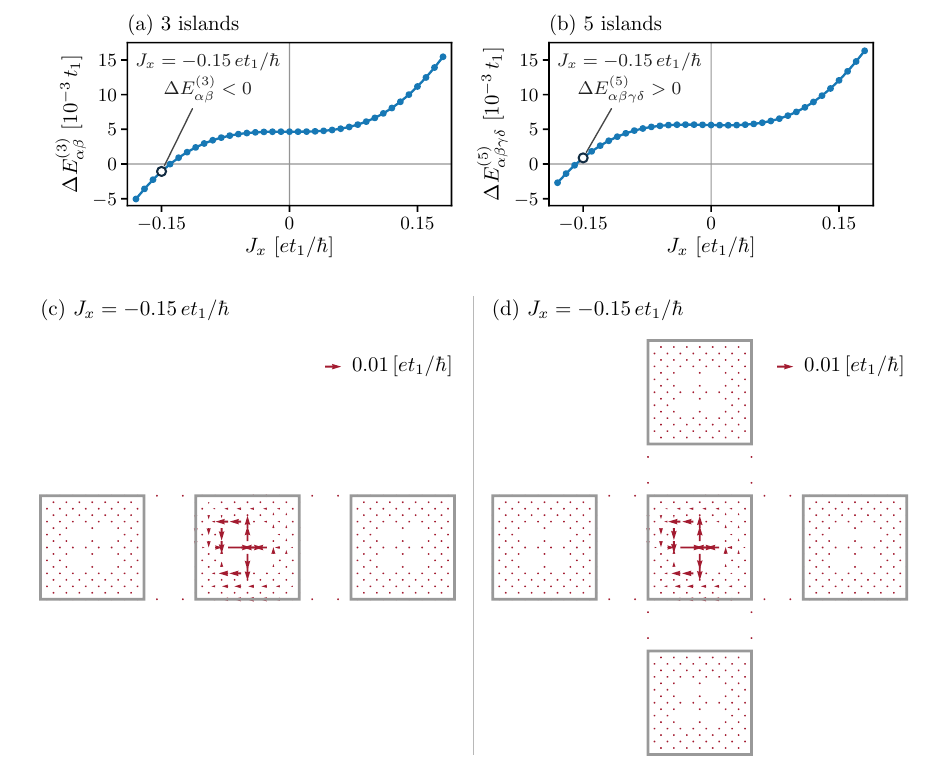}
\caption{TB--TC differences in total energy and bond-current response for the three and five nano-island systems. The left and right outer-nano-islands are in TC ($\alpha=\beta=\mathrm{TC}$). In the five nano-island system the upper and lower outer-nano-islands are also in TC ($\gamma=\delta=\mathrm{TC}$). In both systems, $J_y=0$, $w_i^{(N)}=-2$ on every inter-island loop and $J_{\rm cp}=0.005\,et_1/\hbar$.
(a): Three nano-islands. At $J_x=-0.15\,et_1/\hbar$ (open circle), $\Delta E_{\alpha\beta}^{(3)}<0$.
(b): Five nano-islands. At the same current (open circle), $\Delta E_{\alpha\beta\gamma\delta}^{(5)}>0$.
Both panels use the same current grid and show energy differences in units of $10^{-3}t_1$.
(c): Difference in bond-current responses for three nano-islands at the point marked in (a).
(d): Corresponding difference for five nano-islands at the point marked in (b).
For each state, the bond-current response is the change in current on each bond from $J_x=0$ to the current marked in (a) and (b). Each arrow shows the response with the centre island in TB minus the response with it in TC. Red dots indicate differences that are zero or too small to display as arrows. Both maps show bulk nearest-neighbour bonds and quantum-dot links. Each reference arrow represents $0.01\,et_1/\hbar$. Panels (c) and (d) use the same spatial and arrow-length scales.}\label{fig:response}
\end{figure}

Figure~\ref{fig:response} compares the bond-current responses for TB and TC on the centre-nano-island with all outer-nano-islands in TC, $w_i^{(N)}=-2$ on every inter-island loop and $J_{\rm cp}=0.005\,et_1/\hbar$. At $J_x=0$, the TB--TC energy difference is larger for five nano-islands than for three (Figs.~\ref{fig:response}(a) and (b)). At $J_x=-0.15\,et_1/\hbar$ (Figs.~\ref{fig:response}(c) and (d)), we subtract the TC response from the TB response on each bond and sum the squares of these differences. In both systems, bonds within the centre-nano-island account for more than 99\% of this sum. As $J_x$ decreases from zero to this value, interlayer hopping reduces the energy difference by about $0.022\,t_1$ in both systems. Bulk nearest-neighbour hopping and quantum-dot hopping partially offset this reduction. Over this current interval, the increase in the quantum-dot hopping contribution to the TB--TC energy difference is about seven times as large for five islands as for three. At the marked current, $\Delta E_{\alpha\beta}^{(3)}$ has already changed sign whereas $\Delta E_{\alpha\beta\gamma\delta}^{(5)}$ remains positive.

\section{Concluding remarks}
\label{sec6}

In both the three and five nano-island systems, the external current at which the two levels of a central-flip pair cross depends on the outer-nano-island configuration. With all inter-island winding numbers set to zero and $J_{\rm cp}=0$, we find no crossing within any central-flip pair on the sampled
 three nano-island grid or the sampled five nano-island $J_y=0$ cut. Setting every inter-island winding number to $-2$ gives one crossing point for each central-flip pair on this cut. A steady coupling current shifts the crossing currents by different amounts and can increase the spacing between neighbouring crossing points.

At $J_{\rm cp}=0.005\,et_1/\hbar$ and $J_y=0$, the crossing currents in both systems are grouped according to the number of outer-nano-islands in TC. Fixing the upper and lower outer-nano-islands in TC preserves the crossing order of the three nano-island system. At the crossing points with all outer-nano-islands in TB or all in TC, the minimum absolute energy difference among the other central-flip pairs is larger than for any mixed outer-nano-island configuration. At all four crossing currents for three nano-islands and all sixteen for five nano-islands, only the target pair is degenerate within the numerical accuracy of the calculation.

These static results identify candidate operating points for CCNOT and CCCCNOT operations. 
%If a magnetic field perpendicular to the film couples the two states of the target pair, a gap opens near their zero-field crossing. 
Sweeping the external current through the energy level crossing could drive a Landau--Zener transition. To establish selectivity over a finite sweep and determine the output phases, one must also calculate the couplings and the time evolution. Direct observation of an individual SVILC would test the underlying physical model. Ghost imaging is one possible technique to explore for this purpose \cite{Defienne:2024aa}.

\FloatBarrier
% Confirm the final author review before submission.
\section*{Acknowledgements}
This work was supported by JST SPRING, Japan Grant Number JPMJSP2124. The funder had no role in the study design, data collection, analysis or interpretation, manuscript preparation, or the decision to submit the article for publication.

\section*{Declaration of generative AI use}
Y.T. used Codex (OpenAI) and Claude (Anthropic) to assist with manuscript preparation, scientific programming, and the analysis and visualisation of numerical results. The authors reviewed and revised the content as needed and take full responsibility for the article.

 \bibliographystyle{elsarticle-num} 

\bibliography{SPIN-BCS}


%\begin{thebibliography}{00}


%\bibitem{}

%\end{thebibliography}
\end{document}